\documentclass[runningheads]{llncs}

\usepackage[T1]{fontenc}
\usepackage{lmodern}
\usepackage{xcolor}
\usepackage{amsmath,amssymb}
\usepackage{booktabs}
\usepackage{array}
\newcolumntype{L}[1]{>{\raggedright\arraybackslash}p{#1}}
\usepackage{enumitem}
\usepackage{tikz}
\usetikzlibrary{calc,decorations.pathreplacing}
\usepackage{xurl}
\usepackage[hidelinks]{hyperref}

\newcommand{\parhead}[1]{\vspace{2pt}\noindent\textbf{#1}}

\newcommand{\Mgas}{\,Mgas}
\newcommand{\gwei}{\,gwei}

\begin{document}

\title{Stand-By Transactions: A Counter-Side to\\ Priority Gas Auctions on Arbitrum One}
\titlerunning{Stand-By Transactions on Arbitrum One}

  \author{Duanyang Dan Guo\inst{1} \and Fan Zhang\inst{2} \and Brian Zhu\inst{3}}
  \authorrunning{D. D. Guo et al.}
  \institute{\!\!TLM Labs \and \!\!Yale University \and \!\!Columbia University}

\maketitle

\begin{abstract}
Under Arbitrum One's priority gas auction, a sender's effective priority
fee lies in $[0,\infty)$: it can bid without limit to go earlier, but the
scale stops at zero, so none can offer to go later for a lower price.
Because the base fee is volatile, with spikes, a sender that could wait
but cannot afford a spike is priced out and may move to another chain.
We extend the scale below zero. Stand-by transactions run after every
normal transaction and, when held through a spike, are paid a rebate of
up to a fraction $\zeta < 1$ of the base fee $b$, so their effective
priority fee lies in $[-\zeta b, 0]$. To our knowledge this is the first
scheme that gives an L2 rollup's priority fee a negative side. It rests
on dividing gas into two camps: metered gas, from normal transactions,
sets the base fee as today; unmetered stand-by gas does not, and is
limited to a quota of the slack metered gas leaves. Stand-by senders are
the counter-side to priority bidders: they supply slack when it is
scarce, and the rebate pays them for it. We prove that stand-by
transactions displace no normal transaction: every block has the same
base fee and the same normal transactions, in the same order, with the
same tips and execution, as the same block, from the same history,
without stand-by transactions, under any demand. We also prove that the
quota keeps every window within its target, that the reserve cannot be
drained at a profit, and that no party is worse off in any block, given
its history.
\end{abstract}
\section{Introduction}
\label{sec:intro}

Arbitrum One is an optimistic rollup on Ethereum. Since September 2026
its sequencer has run a priority gas auction (PGA): it collects
transactions for a 125\,ms round and orders them by priority fee,
highest first \cite{aippga,arbpgadocs}. Separately, a controller with six
backlogs, over windows from 9\,s to a day, sets the base fee
\cite{aippricing,arbgasdocs}. The base fee stays at its floor of
0.02\gwei{} while gas use is below every window's target. Gas above a
target builds up that window's backlog, and the fee rises exponentially
with the backlogs (Section~\ref{sec:arbitrum}): a backlog equal to the
window's target rate over its whole length multiplies the fee by $e$.
Gas at twice the
shortest window's target, 120\Mgas{}/s or 30\Mgas{} a block, for that
window's 9\,s multiplies the fee by $e$ from that window alone and by
about 4.2 with all six, starting from empty backlogs (our arithmetic
from~\eqref{eq:fee}). The fee is cheap on average, but a burst can
raise it several-fold.

\parhead{A one-sided scale.} Under PGA a sender's effective priority
fee, what it pays per gas above the base fee, lies in $[0, \infty)$.
Upward the scale has no limit: a sender can always bid more to go
earlier. Downward it stops at zero: below a tip of zero there is only the
base fee, which a transaction pays in full or is rejected. A sender that
would go later in exchange for a lower price has no bid to make. The
scale is tilted to one side by construction: it prices urgency and has
no price for patience.

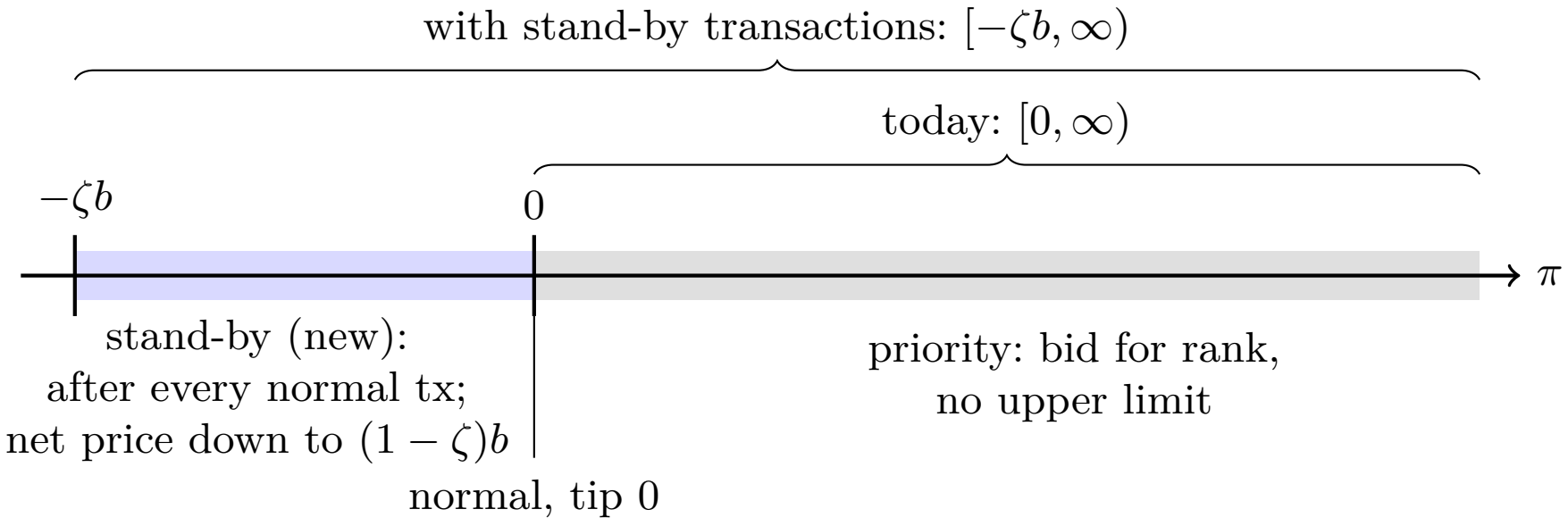
\begin{figure}[t]
\centering
\begin{tikzpicture}[x=1cm,y=1cm,font=\footnotesize]
  \fill[blue!15] (0.6,-0.18) rectangle (4,0.18);
  \fill[gray!25] (4,-0.18) rectangle (11.0,0.18);
  \draw[->,thick] (0.2,0) -- (11.3,0) node[right] {$\pi$};
  \draw[thick] (4,-0.3) -- (4,0.3) node[above] {$0$};
  \draw[thick] (0.6,-0.3) -- (0.6,0.3) node[above] {$-\zeta b$};
  \node[align=center] at (1.95,-0.85) {stand-by (new):\\after every normal tx;\\net price down to $(1-\zeta)b$};
  \draw (4,-0.3) -- (4,-1.35);
  \node[align=center] at (4,-1.65) {normal, tip $0$};
  \node[align=center] at (8.0,-0.75) {priority: bid for rank,\\no upper limit};
  \draw[decorate,decoration={brace,amplitude=4pt}] (4,0.75) -- node[above=3pt] {today: $[0,\infty)$} (11.0,0.75);
  \draw[decorate,decoration={brace,amplitude=4pt}] (0.6,1.45) -- node[above=3pt] {with stand-by transactions: $[-\zeta b,\infty)$} (11.0,1.45);
\end{tikzpicture}
\caption{The scale of effective priority fee $\pi$, paid per gas above
the base fee $b$ net of any rebate. PGA covers $[0,\infty)$; stand-by
transactions add $[-\zeta b, 0]$, bounded below by $\zeta < 1$.}
\label{fig:scale}
\end{figure}

\parhead{The essence of this paper} is to extend the scale below zero
(Fig.~\ref{fig:scale}). A stand-by transaction goes after every normal
transaction, and if it is held through a spike it is paid a rebate of up
to a fraction $\zeta < 1$ of the base fee $b$ it pays. Its effective
priority fee lies in $[-\zeta b, 0]$, and the scale becomes
$[-\zeta b, \infty)$. To our knowledge this is the first scheme that
gives the priority fee of an L2 rollup a negative side.
A negative side
has been proposed for Ethereum's own fee rule, EIP-1559, by admitting transactions below the base fee into
the space a block leaves \cite{guo2026tla,guo2026tlc}; a PGA orders
private transactions in rounds, and Arbitrum's base fee comes from six
windows, so the negative side must be built differently here. 
The lower
end is bounded on purpose: a sender always pays at least $(1-\zeta) b$,
so the floor still stops spam and the rebate cannot be drained at a
profit (Proposition~\ref{prop:reserve}).

\parhead{A counter-side: stand-by senders supply liquidity.} The new side
is not a cheaper copy of the existing one. A priority bid demands
position: it asks to run before others when place and time are scarce. A
stand-by transaction supplies it. Its sender is cost sensitive, willing
to act as slack, and gains nothing from running earlier: it gives up place
and time when they are scarce and keeps its gas out of a spike, which
leaves the room urgent transactions use. In the language of markets it
provides temporal liquidity and urgent bidders take it. As on exchanges
that pay liquidity makers a rebate out of the fees takers pay, the
stand-by rebate comes from a share of priority fees. PGA today has only
takers; we add the makers. Tiered mechanisms \cite{kiayias2023tiered}
also offer slower, cheaper service, by dividing block space among tiers
with their own prices; Section~\ref{sec:related} sets out how
the other side of the market differs.

\parhead{What else is missing.} The negative side also needs two
mechanisms:
\begin{enumerate}[leftmargin=*,itemsep=1pt]
\item \emph{A way for waiting gas to stay out of the fee.} The controller
  counts every unit of gas the chain executes. A transaction that could
  have waited, but runs in a spike, raises the base fee for every other
  transaction exactly as an urgent one does.
\item \emph{A reason to wait.} A patient sender that sets a fee cap below
  the spike fee is rejected and must resubmit, with no bound on what it
  pays later and nothing for having waited.
\end{enumerate}

\parhead{Why it matters.} The fee holds back applications with many
low-value transactions, for which a fraction of a cent adds up, and
applications that must budget fees or pay them for their users, for
which a volatile price is hard to
accept. When the floor doubled on 9 January 2026,
non-spam gas on Arbitrum One fell from 372.3 to 313.1\,Bgas a day, or
15.9 percent, comparing 90 days on each side \cite[Table~3]{wang2026blockspace}.
Yet the chain is mostly idle: total gas in those periods, 474.1 and
391.6\,Bgas a day, is 5.5 and 4.5\Mgas{}/s, about half of the long-run
target of 10\Mgas{}/s (our arithmetic from the same table). The chain
has idle capacity most of the time and too little in bursts. Demand that is priced out
has somewhere to go: other rollups and chains compete for the same
applications.

\begin{figure}[t]
\centering
\begin{tikzpicture}[x=0.88cm,y=0.42cm,font=\small]
  \fill[red!8] (3,0) rectangle (5.5,9.6);
  \node[red!60!black,align=center,font=\footnotesize] at (4.25,10.3) {spike state:\\ stand-by held};
  \fill[gray!35] plot coordinates {(0,0)(0,3)(1,3.2)(2,3)(3,3.5)(3.5,7)(4,8.6)(4.5,8.1)(5,6.5)(5.5,4)(6,3)(7,2.8)(8,3)(9,3.1)(10,3)(10,0)} -- cycle;
  \fill[blue!35] plot coordinates {(0,3)(1,3.2)(2,3)(2.9,3.45)(3,3.5)(3.5,7)(4,8.6)(4.5,8.1)(5,6.5)(5.5,4)(5.6,3.8)(6,3)(7,2.8)(8,3)(8.2,3.03)(9,3.1)(10,3)} -- plot coordinates {(10,3.8)(9,3.9)(8.2,3.83)(8,4.8)(7,4.6)(6,4.8)(5.6,5.6)(5.5,4)(5,6.5)(4.5,8.1)(4,8.6)(3.5,7)(3,3.5)(2.9,4.25)(2,3.8)(1,4.0)(0,3.8)} -- cycle;
  \draw[thick,dashed] (0,6.6) -- (10,6.6) node[right,font=\footnotesize] {target $S_k$};
  \draw[densely dotted] (0,5.7) -- (10,5.7) node[right,font=\footnotesize] {$(1-m_k)S_k$};
  \draw[->] (0,0) -- (10.2,0) node[below left,font=\footnotesize] {time};
  \draw[->] (0,0) -- (0,10.8) node[above,font=\footnotesize] {gas per second};
  \node[font=\footnotesize] at (1.5,1.5) {metered (normal)};
  \node[font=\footnotesize,blue!50!black] at (1.9,5.0) {unmetered (stand-by)};
  \draw[->,blue!50!black] (6.8,7.9) node[above,font=\footnotesize,align=center] {released into slack} -- (6.6,5.1);
\end{tikzpicture}
\caption{Two camps of gas over a spike, for one window $k$ (schematic,
not data). $S_k$ is the window's gas target (Section~\ref{sec:arbitrum});
$m_k$ is a margin that keeps stand-by gas below it (rule M2,
Section~\ref{sec:standby}). Only metered gas enters the backlog and sets
the base fee. Unmetered stand-by gas fills slack below the quota line
$(1-m_k)S_k$, is held while the fee is in a spike, and is released when
the spike ends.}
\label{fig:camps}
\end{figure}
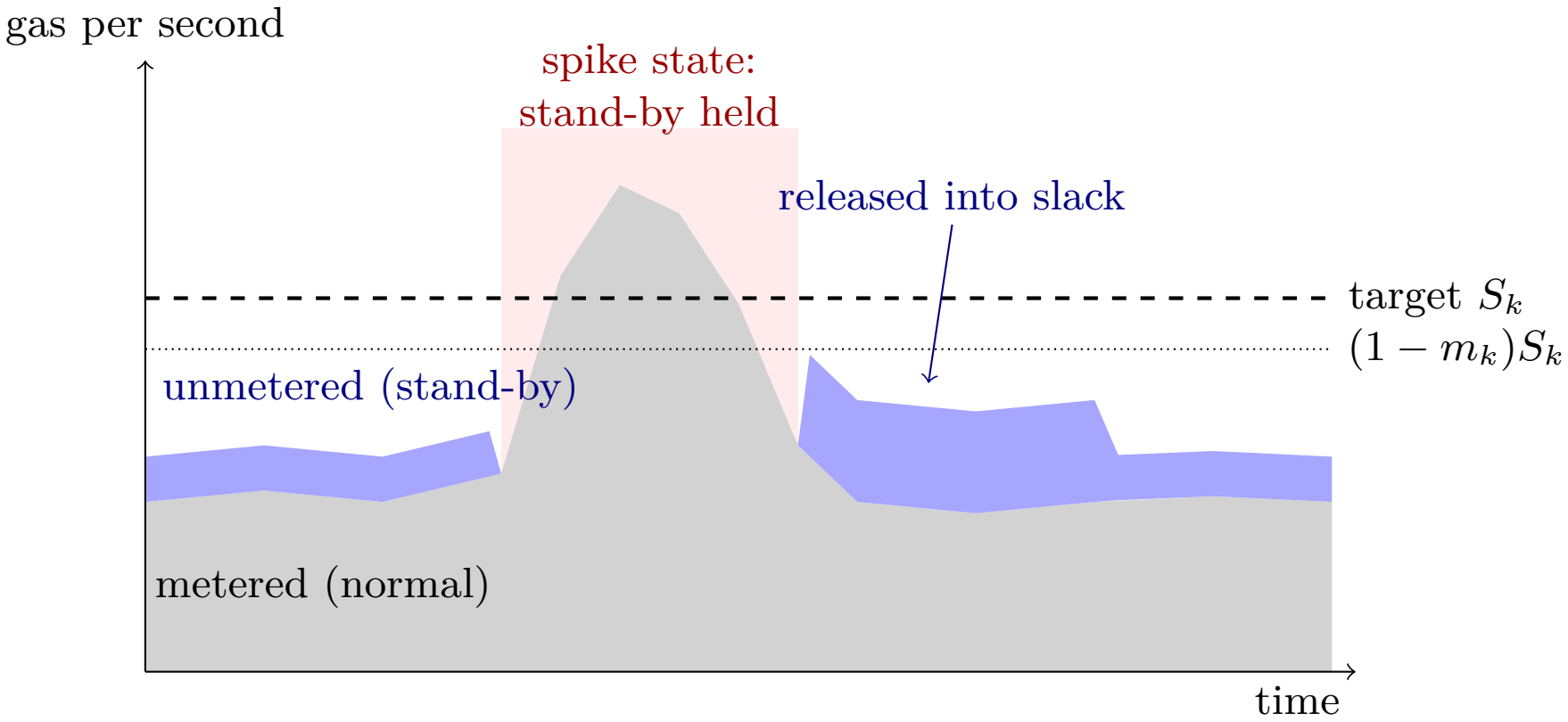

\parhead{The idea: two camps of gas.} Today all gas is metered: it enters
the backlogs that set the base fee. We divide gas into two camps
(Fig.~\ref{fig:camps}). \emph{Metered} gas, from normal transactions,
enters the backlogs and sets the base fee as now. \emph{Unmetered} gas,
from a new class of \emph{stand-by} transactions, does not. It is
bounded by quantity instead of by price: it runs only after every normal
transaction of a block, only within a quota of the slack that metered gas
leaves in each window, and not at all while the fee is in a spike. A
stand-by transaction declares a deadline and a fee cap and pays the base
fee when it runs.

\parhead{What the rebate pays for.} A stand-by transaction held through a
spike agrees to act as slack when the chain is congested. Its gas is then not
among the metered gas while the fee is rising, so under the same load
the base fee every admitted transaction pays is no higher, and higher
whenever that gas would have entered a positive backlog
(Proposition~\ref{prop:camps}). A \emph{defer rebate} pays for that
wait. It is at most a fraction $\zeta < 1$ of the base fee the
transaction pays when it runs, and comes from a capped reserve funded by
a share of priority fees, the revenue that rises with congestion.

\parhead{What must be proved.} Any new class that shares blocks with
existing traffic invites the question whether it crowds that traffic
out: by raising the fee, by taking space, or by delaying blocks. Our
answer rests on one step. Because the fee is computed from metered gas
alone, stand-by transactions cannot change it, and because they run
after every normal transaction and only in time the block has left, they
cannot take a normal transaction's place.

\parhead{Contributions.}
\begin{enumerate}[leftmargin=*,itemsep=1pt]
\item \emph{A negative side for the priority gas auction.} We extend the
  scale of effective priority fee from $[0,\infty)$ to
  $[-\zeta b,\infty)$ with a stand-by class (Section~\ref{sec:standby}),
  built on a division of gas into two camps, without changing PGA's order
  or fee rule for normal transactions.
\item \emph{No displacement.} In every block, the base fee and the normal
  transactions included, their order, tips and execution are those of
  the same block without stand-by transactions
  (Theorem~\ref{thm:nodisplace}). No assumption on demand or state is
  needed, for the same history. Metering the same gas instead would raise the fee
  (Proposition~\ref{prop:camps}): the camps must stay separate.
\item \emph{Safety over six windows.} Stand-by gas never adds more to a
  window than the slack measured when it was released, and a margin
  keeps every window within its target (Lemma~\ref{lem:quota},
  Corollary~\ref{cor:margin}).
\item \emph{A payment without leakage.} The reserve never pays more than
  it holds, pays at most a share $\sigma$ of priority fees, and costs an
  attacker at least $(1-\zeta)/\zeta$ times what it drains
  (Proposition~\ref{prop:reserve}). Block by block, normal senders are
  unchanged and stand-by senders, the Developer Guild and the DAO are no
  worse off (Theorem~\ref{thm:pareto}).
\item \emph{Who decides.} We trace the fee recipients on chain to the
  DAO's treasury, which makes the DAO the party whose revenue changes and
  the party that must approve the change (Section~\ref{sec:arbitrum}).
\end{enumerate}
\section{How Arbitrum One Prices Gas}
\label{sec:arbitrum}

\parhead{Order.} Under PGA the sequencer divides each 250\,ms block into
two rounds of 125\,ms \cite{aippga,arbpgadocs}. A transaction that
arrives during a round waits for the next one. Inside a round,
transactions are ordered by effective priority fee per gas,
$p_i = \min\{\bar p_i, \bar f_i - b\}$, where $\bar p_i$ is the sender's
maximum priority fee, $\bar f_i$ its maximum fee and $b$ the base fee. A
transaction is included only if $\bar f_i \ge b$, and is dropped if not
included within 12\,s. A block closes at 32\Mgas{}, half its hard limit
of 64\Mgas{}. That is 128\Mgas{}/s, more than twice the shortest window's
fee target, so almost
every valid transaction fits in the round after it arrives: what
transactions compete for is order, not inclusion.

\parhead{Base fee.} Backlog $k$, with level $B_k$, has a target $S_k$ (gas per second) and a
window $W_k$ \cite{aippricing,arbgasdocs}:
\begin{center}\small
\begin{tabular}{lcccccc}
\toprule
$k$ & 1 & 2 & 3 & 4 & 5 & 6\\
\midrule
$S_k$ (Mgas/s) & 60 & 41 & 29 & 20 & 14 & 10\\
$W_k$ (s) & 9 & 52 & 329 & 2{,}105 & 13{,}485 & 86{,}400\\
\bottomrule
\end{tabular}
\end{center}
Every transaction adds its execution gas to every backlog; each second,
each backlog falls by its target, never below zero. The base fee is
\begin{equation}
  b = F_0 \exp\Bigl(\sum_{k=1}^{6} \frac{B_k}{S_k W_k}\Bigr),
  \label{eq:fee}
\end{equation}
with floor $F_0 = 0.02$\gwei{} since 9 January 2026 \cite{nitrosrc}. We
read the six constraints from the ArbGasInfo precompile on
14 November 2026 (ArbOS~61); they match the table. The targets reflect
how fast a reference node can execute and how fast state may grow
\cite{aippricing}, so they protect nodes as well as price congestion.
Section~\ref{sec:properties} uses only two facts about~\eqref{eq:fee}:
the fee is increasing in every backlog, and equals $F_0$ when all
backlogs are zero.

\parhead{L1 data fee.} Each transaction also pays for its share of the
batches posted to Ethereum, as extra gas units priced per byte of its
compressed size \cite{nitrosrc}. These units do not enter the backlogs.

\parhead{Who receives the fees.} The base fee is not burned. ArbOS pays
it, with the priority fee, to two fee accounts \cite{arbfeemgmt}. We
read both accounts from the ArbOwnerPublic precompile: on Arbitrum One
both are distributor contracts whose only payee is the DAO's Treasury
Timelock, and every payout between 13 July and 9 November 2026 went to it
(our query, public endpoint, 9 November 2026) \cite{arbdaofees}. The DAO
pays 3 percent of priority fees to a Developer Guild by a vote every six
months \cite{aippga}. The L1 data fee goes to the Arbitrum Foundation,
which posts the batches, to cover their cost \cite{arbdaofees}. The DAO
is therefore the residual claimant of the base fee: a lower base fee is
revenue the DAO does not receive.

\parhead{Who decides.} The DAO is the holders of the ARB token and their
delegates. A change to ArbOS or to a fee recipient needs chain-owner
permission and is a constitutional proposal: a quorum of half the
delegated votable tokens, a 14-day vote and delays on Arbitrum One and
Ethereum, at least 42 days in all \cite{arbdaoconst}. The sequencer is
run by the Arbitrum Foundation.
\section{Stand-By Transactions}
\label{sec:standby}

\parhead{What stand-by means.} We use the word as airlines do. A
stand-by passenger flies in a seat left empty, boards after the confirmed
passengers, pays a lower fare, and gives way when the flight is full. A
stand-by sender has three traits.
\begin{enumerate}[leftmargin=*,itemsep=1pt]
\item \emph{Cost sensitive.} It runs only at a price at or below its fee
  cap $c$, and the rebate is part of what brings the price within reach.
\item \emph{Willing to act as slack.} It accepts running after every normal
  transaction and being held while the fee is in a spike.
\item \emph{No gain from running earlier.} Up to its deadline $D$, its
  value for execution is flat in time, or falls with time by less than
  the fee it saves by waiting out a spike.
\end{enumerate}
A normal transaction with a tip of zero is also indifferent to its place
in a round, but it pays the full base fee whenever it arrives and is not
held. What separates a stand-by sender is the first two traits together: it offers slack and asks to be paid for it.

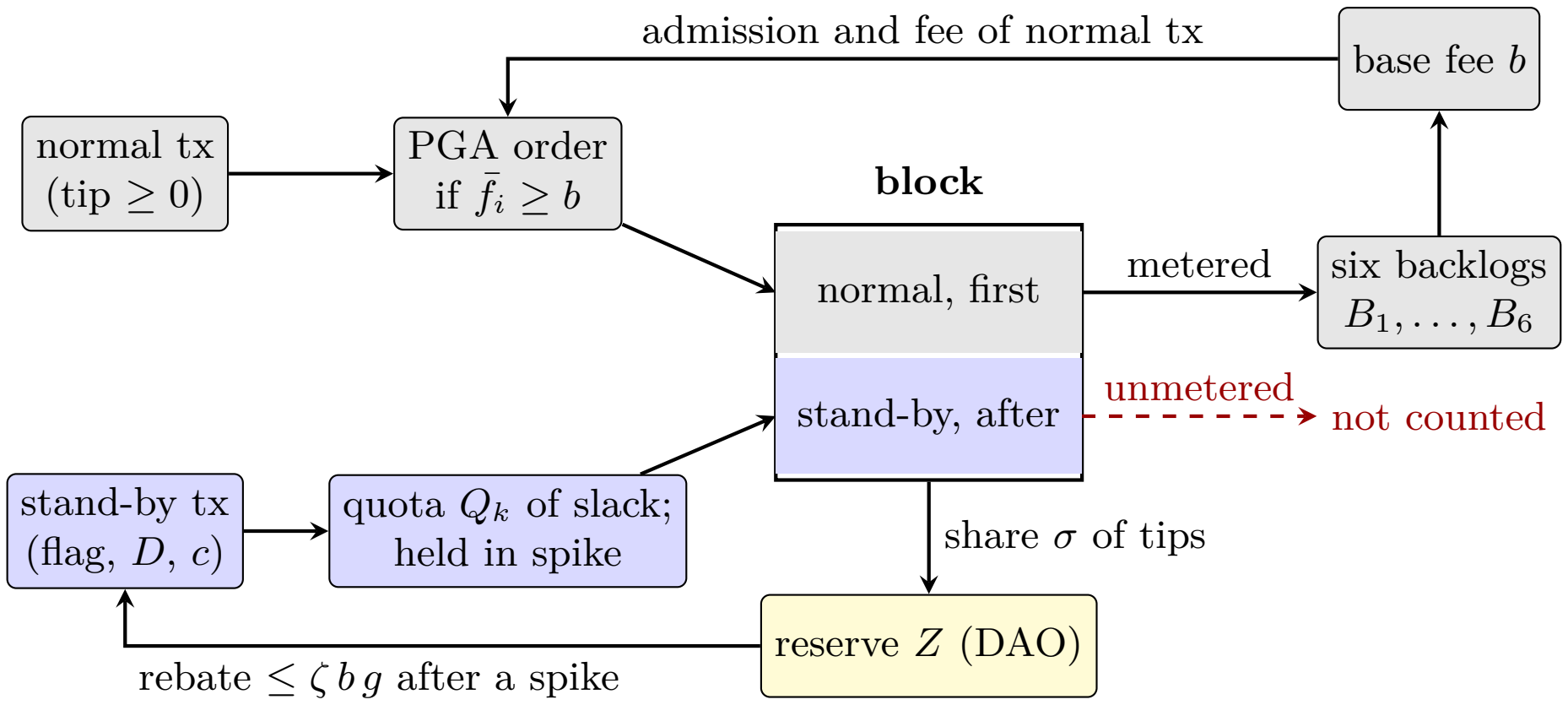
\begin{figure}[t]
\centering
\begin{tikzpicture}[font=\footnotesize,
  box/.style={draw,rounded corners=2pt,align=center,inner sep=3pt,minimum height=0.8cm},
  arr/.style={->,>=stealth,thick}]
  \node[box,fill=gray!20] (nt) at (0,1.4) {normal tx\\(tip $\ge 0$)};
  \node[box,fill=blue!15] (st) at (0,-1.4) {stand-by tx\\(flag, $D$, $c$)};
  \node[box,fill=gray!20] (pga) at (3.0,1.4) {PGA order\\if $\bar f_i \ge b$};
  \node[box,fill=blue!15] (q) at (3.0,-1.4) {quota $Q_k$ of slack;\\held in spike};
  \node[draw,thick,minimum width=2.4cm,minimum height=2.0cm] (blk) at (6.3,0) {};
  \node[font=\footnotesize\bfseries] at (6.3,1.35) {block};
  \fill[gray!20] (5.1,0.0) rectangle (7.5,0.95);
  \fill[blue!15] (5.1,-0.95) rectangle (7.5,-0.05);
  \node[align=center] at (6.3,0.47) {normal, first};
  \node[align=center] at (6.3,-0.5) {stand-by, after};
  \node[box,fill=gray!20] (bk) at (10.3,0.47) {six backlogs\\$B_1,\dots,B_6$};
  \node[box,fill=gray!20] (bf) at (10.3,2.3) {base fee $b$};
  \node[box,fill=yellow!20] (rz) at (6.3,-2.3) {reserve $Z$ (DAO)};
  \node[red!60!black,align=left] (nc) at (10.3,-0.5) {not counted};
  \draw[arr] (nt) -- (pga);
  \draw[arr] (st) -- (q);
  \draw[arr] (pga) -- (5.1,0.47);
  \draw[arr] (q) -- (5.1,-0.5);
  \draw[arr] (7.5,0.47) -- node[above] {metered} (bk.west);
  \draw[arr,dashed,red!60!black] (7.5,-0.5) -- node[above] {unmetered} (nc.west);
  \draw[arr] (bk) -- (bf);
  \draw[arr] (bf.west) -| node[above,pos=0.25] {admission and fee of normal tx} (pga.north);
  \draw[arr] (blk.south) -- node[right] {share $\sigma$ of tips} (rz.north);
  \draw[arr] (rz.west) -| node[below,pos=0.3] {rebate $\le \zeta\, b\, g$ after a spike} (st.south);
\end{tikzpicture}
\caption{The two camps. Normal transactions are ordered by PGA and go
first; their gas is metered and sets the base fee. Stand-by transactions
go after them, within a quota of slack, and their gas is not counted. A
share $\sigma$ of priority fees funds a reserve that pays the rebate.
$Q_k$ is the quota of M2; $g$ is the transaction's execution gas (M4).}
\label{fig:flow}
\end{figure}

We call every transaction without the stand-by flag \emph{normal},
whatever its tip. Fig.~\ref{fig:flow} shows the design; it has five
parts.

\parhead{M1. Flag.} A stand-by transaction carries a flag, a deadline
$D$ and a fee cap $c$. It pays no priority fee. The sequencer never
places it ahead of a normal transaction in the same block, and drops it
at no charge if it has not run by $D$.

\parhead{M2. Quota and time.} For each window $k$, the stand-by gas
included in the last $W_k$ seconds may not exceed
\[
  Q_k = \max\{0,\; (1 - m_k)\, S_k W_k - O_k\},
\]
where $O_k$ is the normal gas included in the same $W_k$ seconds and
$m_k \in [0,1)$ is a margin. Stand-by transactions use only block space
and execution time left after every normal transaction of the block, so
they never delay the next block. The sequencer enforces the time rule
directly: it executes each stand-by transaction on a copy of the state,
and if the time left runs out first, it discards the copy and leaves the
transaction out of the block. Inclusion is the
sequencer's choice, so other nodes see only the transactions it keeps.
A cap on the gas of each stand-by transaction limits the time wasted
this way.

\parhead{M3. Two camps.} Gas from normal transactions is metered: it
enters the six backlogs, as all gas does today. Gas from stand-by
transactions is not: it plays no part in setting the base fee, and its
amount is bounded by M2 instead. Stand-by transactions pay the base fee
in force when they run, and the L1 data fee and storage charges in full.

\parhead{M4. Defer rebate.} A second is in the \emph{spike state} if some
backlog has reached a threshold $\theta_k$; with~\eqref{eq:fee},
$\theta_k = S_k W_k \ln \kappa$ means that window $k$ alone has raised
the fee to $\kappa$ times the floor. In the spike state the sequencer
holds every stand-by transaction. A stand-by transaction $j$ that was held
in at least one such block and runs later is owed a rebate
\[
  y_j = \zeta\, b_{r_j}\, g_j, \qquad 0 \le \zeta < 1,
\]
where $r_j$ is the second in which it runs, $g_j$ its execution gas and
$b_{r_j}$ the base fee it pays then.

\parhead{M5. Reserve.} A share $\sigma$ of the DAO's part of priority
fees goes to a reserve $Z$, held by the DAO, up to a cap $\bar Z$; the
rest goes to the DAO as today. The reserve starts empty, $Z_0 = 0$. In block $n$, with $T_n$ the DAO's part of
the block's priority fees, the funds available are
$A_n = \min\{\bar Z, Z_n + \sigma T_n\}$. Claims above $A_n$ are paid pro
rata, so the rebates paid satisfy $Y_n \le A_n$, and
$Z_{n+1} = A_n - Y_n$.

\parhead{Where stand-by transactions sit on the scale.} Define the
effective priority fee of a transaction as what it pays per gas above the
base fee in force when it runs, net of any rebate. For a normal
transaction it is its tip $p_i \ge 0$. For a stand-by transaction it is
$\pi_j = -\hat y_j / g_j$, where $\hat y_j \le y_j$ is the rebate it is paid, so
$\pi_j \in [-\zeta b_{r_j}, 0]$. In order, too, it sits below zero: it
runs after every normal transaction of its block, including those with a
tip of zero (M1). At a base fee $b$, the two classes together cover $[-\zeta b, \infty)$.

\parhead{Why the rebate is paid.} The stand-by transaction gives the
chain slack when it is congested: its gas is kept out of the metered camp
while the fee is rising, which keeps the base fee lower for every
admitted transaction under the same load (Proposition~\ref{prop:camps}).
Whether a given transaction would otherwise have run in the spike cannot
be observed. A sender indifferent to timing can flag and collect the
rebate without having changed what it would have done. The rebate is
therefore a discount set by formula for a declared class, and what bounds
its cost is the rule, not a measurement: $\zeta$ per unit of base fee,
the cap $\bar Z$ and the share $\sigma$ (Proposition~\ref{prop:reserve}).

\parhead{Who sets the flag.} A flagged transaction has no priority and is held
for the whole spike. A sender whose value is lost within a round or
within the spike gains at most $\zeta b_{r_j} g_j$ and loses its value,
so urgent senders do not flag. A patient sender in a spike compares the
spike fee now with $(1-\zeta)$ times a later fee capped by $c$: most of
its saving comes from leaving the spike, and the class gives it a way to
leave in one submission with a known maximum price.

\parhead{Where each rule is implemented.} M1 and M2 are sequencer policy. M3 to M5
change which gas feeds the backlogs and add a payout and a reserve; they
are ArbOS changes and need a constitutional proposal. PGA's order of
normal transactions and the fee rule~\eqref{eq:fee} are unchanged.
\section{Properties}
\label{sec:properties}

\parhead{Model.} Time runs in seconds $t = 1, 2, \dots$, four blocks a
second. Gas included in second $t$ is $O_t$ from normal and $P_t$ from
stand-by transactions. Backlog $k$ evolves as
\begin{equation}
  B_{k,t} = \max\{0,\; B_{k,t-1} + M_t - S_k\},
  \label{eq:backlog}
\end{equation}
where $M_t$ is the metered gas: $M_t = O_t + P_t$ if all gas is
metered, $M_t = O_t$ under M3. The base fee in a block of second $t$ is
$b_t = F(B_{1,t-1}, \dots, B_{6,t-1})$, with $F$ given
by~\eqref{eq:fee}. For an interval $(u, v]$, $O(u, v]$ and $P(u, v]$ are
the normal and stand-by gas included in it. M2 requires, for every second
$s$ in which stand-by gas is included and every $k$, counting that gas,
\begin{equation}
  P(s - W_k, s] + O(s - W_k, s] \le (1 - m_k)\, S_k W_k .
  \label{eq:quota}
\end{equation}
A block has a capacity: its gas limit and the time the sequencer has to
build it. In each block the sequencer takes the pending normal
transactions with $\bar f_i \ge b_t$, orders them as PGA does and fills
the capacity in that order.

\subsection{No displacement}

\begin{theorem}[no displacement]\label{thm:nodisplace}
Under M1 to M3, for every history and every block:
\begin{enumerate}[label=(\alph*),leftmargin=*]
\item the base fee $b_t$ is a function of normal gas alone;
\item the block begins with the normal transactions PGA selects from the
  pending normal transactions at base fee $b_t$ with the whole capacity,
  in PGA's order, and every stand-by transaction comes after them;
\item removing every stand-by transaction from the block leaves its base
  fee, the normal transactions it includes, their order, their tips and
  their execution (gas used, L1 data fee, state changes) unchanged.
\end{enumerate}
\end{theorem}

\begin{proof}
(a) Under M3, $M_t = O_t$; induct on $t$ with~\eqref{eq:backlog}.
(b) By M1 no stand-by transaction is placed ahead of a normal one, and by
M2 stand-by transactions use only space and time left after every normal
transaction. The normal part of the block is therefore PGA's choice with
the whole capacity, and its inputs are $b_t$ and the pending normal
transactions.
(c) With the same history, the backlogs at the end of second $t-1$ are
the same, so by (a) $b_t$ is the same, and the pending normal
transactions are the same; by (b) the normal transactions, their order
and their tips $\min\{\bar p_i, \bar f_i - b_t\}$ are the same. They run
first, from the same state at the start of the block, and execution is
deterministic, so each one uses the same gas, pays the same L1 data fee
and makes the same state changes.
\end{proof}

The proof needs no assumption on demand, on state or on the L1 price,
because the normal transactions of a block are a prefix of it: they run
before any stand-by transaction of that block can affect them, and the
fee they face was fixed by metered gas before the block began.
An
analysis of EIP-1559 \cite{guo2026tlc} makes the same separation for a
single per-block target; here the room left for the second camp is a
quota of slack over six windows, and the guarantee extends to execution
within the block.

\subsection{Why the camps must stay separate}

\begin{proposition}[metering raises the fee]\label{prop:camps}
Fix the normal gas included in every second, $(O_t)$, and the stand-by
gas $(P_t)$. Compare metering only normal gas (M3) with metering all gas.
In every second, every backlog and the base fee are at least as high when
all gas is metered. If in some second $t$ we have $P_t > 0$ and
$B_{k,t-1} + O_t > S_k$ for some $k$, where $B$ is the backlog under M3,
the base fee in second $t+1$ is strictly higher when all gas is metered.
\end{proposition}

\begin{proof}
Let $B'$ be the backlogs when all gas is metered. Since
$x \mapsto \max\{0, x - S_k\}$ is nondecreasing, induction
on~\eqref{eq:backlog} from common starting backlogs gives
$B'_{k,t} \ge B_{k,t}$ for all $k$ and $t$. In the second case,
$B'_{k,t} \ge B_{k,t-1} + O_t + P_t - S_k > B_{k,t-1} + O_t - S_k =
B_{k,t}$, and $F$ is strictly increasing in each backlog.
\end{proof}

The same gas, metered, raises the base fee that every normal transaction
faces, so normal transactions with fee caps below it are rejected.
Unmetered, it changes nothing for them (Theorem~\ref{thm:nodisplace}).
This is the reason for M3. Read the other way, it is what the rebate pays
for: gas that a patient sender holds back from a spike is gas the fee
would otherwise have counted.

\subsection{Safety over six windows}

\begin{lemma}[quota bound]\label{lem:quota}
Under~\eqref{eq:quota}, for every window $k$ and second $t$, let $s^*$ be
the last second in $(t - W_k, t]$ in which stand-by gas was included.
Then
\[
  O(t - W_k, t] + P(t - W_k, t] \le (1 - m_k)\, S_k W_k + O(s^*, t].
\]
If no stand-by gas was included in $(t - W_k, t]$, total gas is normal
gas alone.
\end{lemma}

\begin{proof}
All stand-by gas in $(t - W_k, t]$ lies in
$(t - W_k, s^*] \subseteq (s^* - W_k, s^*]$, so by~\eqref{eq:quota} at
$s^*$, $P(t - W_k, t] \le (1 - m_k) S_k W_k - O(s^* - W_k, s^*]$. Add
$O(t - W_k, t]$ and use
$O(t - W_k, t] - O(s^* - W_k, s^*] \le O(s^*, t]$.
\end{proof}

\begin{corollary}\label{cor:margin}
If normal gas in every span shorter than $W_k$ that begins in a second
with stand-by gas is at most $m_k S_k W_k$, total gas in every interval
of length $W_k$ is at most $S_k W_k$.
\end{corollary}

Stand-by gas never adds more to a window than the slack measured when it
was released. What can push a window past its target afterwards is a
rise in normal gas, which would occur without the class as well; the
margin $m_k$ keeps the stand-by gas already in the window from turning
that rise into a breach.

\subsection{The reserve and who gains}

\begin{proposition}[reserve]\label{prop:reserve}
Under M4 and M5:
\begin{enumerate}[label=(\alph*),leftmargin=*]
\item the reserve never goes below zero, and total rebates up to any
  block are at most $\sigma$ times the DAO's part of priority fees up to
  that block;
\item a stand-by transaction pays at least $(1 - \zeta)\, b_{r_j} g_j$ in
  base fee, so one created only to collect the rebate loses money, and
  taking an amount $X$ out of the reserve requires paying at least
  $\frac{1-\zeta}{\zeta} X$ in base fee.
\end{enumerate}
\end{proposition}

\begin{proof}
(a) $Y_n \le A_n$ gives $Z_{n+1} = A_n - Y_n \ge 0$. Since
$A_n \le Z_n + \sigma T_n$, $Y_n \le \sigma T_n + Z_n - Z_{n+1}$; sum over
blocks with $Z_0 = 0$. (b) The rebate is at most $\zeta b_{r_j} g_j$ and
the transaction pays $b_{r_j} g_j$. Rebates of $X$ need base fees of at
least $X/\zeta$, of which at most $X$ comes back.
\end{proof}

With $\zeta \le 1/2$, draining the reserve costs at least what it
drains. At $\zeta = 1$ the bound would vanish and the floor would no
longer stop spam sent during spikes, which is why M4 takes $\zeta < 1$.

\begin{theorem}[no party worse off, block by block]\label{thm:pareto}
Fix a history and a block. Compare the block under M1 to M5 with the
block built from the same history without its stand-by transactions.
Suppose the fee recipients are as today (Section~\ref{sec:arbitrum}),
and each stand-by sender chose $D$ and $c$ so that running on those terms
is worth what it pays. Then:
\begin{enumerate}[label=(\alph*),leftmargin=*]
\item every normal transaction is included, ordered, charged and
  executed as without stand-by transactions;
\item every stand-by sender is at least as well off;
\item the Developer Guild receives the same;
\item the DAO, counting the reserve as its own, receives at least
  $(1 - \zeta) \sum_j b_{r_j} g_j \ge 0$ more, summed over the stand-by
  transactions of the block, and strictly more if one of them runs.
\end{enumerate}
\end{theorem}

\begin{proof}
(a) is Theorem~\ref{thm:nodisplace}(c). (b) A stand-by transaction either
runs before $D$ at a base fee of at most $c$, less any rebate, on terms
its sender chose, or is dropped at no charge. (c) Priority fees come from
normal transactions only and are unchanged by (a); M5 draws only on the
DAO's part. (d) By (a) the base fees and priority fees of normal
transactions are unchanged, and moving $\sigma T_n$ into the reserve
keeps it with the DAO. The new inflow is the base fee of the block's
stand-by transactions, $\sum_j b_{r_j} g_j$; the new outflow is their
rebates, at most $\zeta \sum_j b_{r_j} g_j$.
\end{proof}

\parhead{What the results cover.} Theorems~\ref{thm:nodisplace}
and~\ref{thm:pareto} compare a block with the same block without its
stand-by transactions. Across blocks, the backlogs hold no stand-by gas
and the reserve stays with the DAO, so the fee mechanism carries nothing
from one block to the next. The one channel left is state: a later normal
transaction that reads state a stand-by transaction wrote can behave
differently, as it can after any earlier transaction. The Foundation
recovers the L1 cost of stand-by data through the same L1 data fee as any
other data. Neither result says how large the benefit of the class is;
that is the subject of Section~\ref{sec:benefit}.
\section{What Decides the Benefit}
\label{sec:benefit}

Section~\ref{sec:properties} shows that the class costs normal senders
nothing in any block. How much it gains depends on quantities that must
be measured, and we state them rather than estimate them here.

\parhead{How often the fee is in a spike.} The rebate is paid, and gas is
held back, only in the spike state. If the chain is rarely there, the
class is mainly a service of price certainty for patient senders, and
the stabilizing effect on the fee is small. The record of base-fee
episodes under the current six-window rule, which public block headers
allow, decides this, and also sets the thresholds $\theta_k$ and margins
$m_k$.

\parhead{How much patient gas runs in spikes.} The lower fee of
Proposition~\ref{prop:camps} applies only to gas that would otherwise
have run in a spike and moves into the class. Stand-by demand that would
not have come at all leaves normal senders exactly as they are
(Theorem~\ref{thm:nodisplace}) and adds base-fee revenue.

\parhead{How strongly demand responds to the fee.} The floor rise of
9 January 2026 implies an arc elasticity of non-spam gas of about
$-0.26$ (our arithmetic from \cite[Table~3]{wang2026blockspace}), a total
elasticity that includes senders who stopped transacting; the comparison
is before and after, not causal. Anchuri and Mamageishvili
\cite{elasticity2026} estimate the elasticity on Arbitrum holding the
number of transactions fixed at $-0.036$ (standard error 0.014). The gap
suggests that much of the response is in whether senders transact at
all, the margin a stand-by class addresses.

\parhead{What the DAO trades.} Theorem~\ref{thm:pareto} compares with
the chain without stand-by senders. If patient senders already transact
in spikes and move into the class, the DAO receives less base fee in
spikes, from them and from normal senders who now pay a lower fee. In
exchange the fee is lower and more predictable in spikes, the aim
Arbitrum's pricing changes have stated \cite{aippricing,arbblogpeak}.
Whether that is worth it is the DAO's decision, and the constitutional
vote of Section~\ref{sec:arbitrum} is where it would be made.

\parhead{Who gains, and why.} The answer has three layers, which differ
in how firmly they are established.

\emph{What is proved on Arbitrum.} Against a chain without stand-by senders, no
party is worse off in any block (Theorem~\ref{thm:pareto}). This is the
comparison that fits under-served demand. A cost-sensitive sender priced
out by the fee's level or its tail has somewhere else to go: other
rollups and other chains compete for the same applications on fee level
and predictability, and users and developers can move between them. For such demand the
alternative to the stand-by tier is not a normal transaction on Arbitrum
but no transaction there at all. Where patient senders already transact
in spikes, the change is instead a transfer from the DAO's spike revenue
to senders, as above.

\emph{What theory says about welfare.} A lower base fee for existing senders is
mostly a transfer, since the base fee goes to the DAO. The gain in
welfare comes from output. Selling a lower class of service raises
welfare when it raises output \cite{varian1985price}, and here it does:
the stand-by tier serves cost-sensitive demand without lowering what
urgent senders pay, in slack the chain would otherwise leave idle at
almost no marginal cost. A discount for accepting interruption is the
priority service of Chao and Wilson \cite{chao1987priority}, under which
every class can be better off. How large the gain is depends on the quantities above.

\emph{What to measure beyond Arbitrum.} Arbitrum posts its data to
Ethereum. Stand-by gas that runs in slack adds to batches that are posted
anyway, which spreads each batch's fixed cost wider and adds steady
demand for Ethereum's data space; this channel can be measured from
Arbitrum's batches on Ethereum. The same negative side has been proposed
for Ethereum's own fee rule \cite{guo2026tla,guo2026tlc}, so the idea
applies to the L1 and to its rollups.
\section{Related Work}
\label{sec:related}

\parhead{Admission below the base fee.} A negative value for the
priority fee under EIP-1559, buying a later place, is proposed in
\cite{guo2026tla}. An analysis of EIP-1559 \cite{guo2026tlc} shows that patient demand metered with ordinary demand
displaces it, and that excluding it from the controller and admitting it
only into residual block space leaves ordinary transactions unchanged.
We state the step as a division of gas into two camps and apply it to
Arbitrum's controller with six windows, where the room for the second
camp is a quota of slack over each window and the targets also protect
nodes.

\parhead{Tiered mechanisms.} Kiayias et al.\ \cite{kiayias2023tiered}
divide block space into tiers, each with its own EIP-1559 price and a
fixed delay; lower tiers wait longer and pay less. A stand-by tier is a
lower tier in that sense. Table~\ref{tab:tiers} sets out how it differs.
Tiers sell lower levels of service from one side; stand-by transactions
add the other side of the market: senders who supply slack and are paid
for it.

\begin{table}[t]
\centering\small
\caption{Tiered mechanisms \cite{kiayias2023tiered} and the stand-by tier.}
\label{tab:tiers}
\begin{tabular}{L{2.0cm}L{4.4cm}L{4.9cm}}
\toprule
 & tiered mechanisms & stand-by tier\\
\midrule
block space & a share of every block per tier, which faster tiers lose & no share: only slack left by normal gas (M2)\\\addlinespace
effect on the main class & capacity of the main class falls & none: no normal transaction displaced (Theorem~\ref{thm:nodisplace})\\\addlinespace
price & each tier's own EIP-1559 controller & the main base fee less a rebate from priority fees: priority fee in $[-\zeta b, 0]$\\\addlinespace
delay & fixed per tier, for every transaction & held only in spikes, up to a deadline the sender declares\\\addlinespace
setting & generic chain, no tips & L2 priority gas auction, six-window controller\\\addlinespace
\bottomrule
\end{tabular}
\end{table}

\parhead{Ordering on Arbitrum.} Messias and Ferreira Torres
\cite{messias2026express} measure Timeboost, its concentration and its
spam. Wang et al.\ \cite{wang2026blockspace} measure spam on Base and
Arbitrum and its response to the floor rise, and Solmaz et al.\
\cite{solmaz2025optimistic} measure optimistic MEV on rollups. These
works study the urgent side of ordering; we add the patient side.

\parhead{Fee mechanisms and priority service.} Roughgarden
\cite{roughgarden2021eip1559}, Chung and Shi \cite{chung2023foundations}
and Bahrani et al.\ \cite{bahrani2024tfm} study the incentive properties
of transaction fee mechanisms. Our class leaves the existing mechanism
in place for normal transactions, so what we prove is non-interference
with it. Chao and Wilson \cite{chao1987priority} price interruptible
service by priority class, the closest analogue of a stand-by class.
\section{Conclusion}
\label{sec:conclusion}

Arbitrum One's priority gas auction lets a sender bid on a scale of
$[0,\infty)$: it has a price for going earlier but none for going later, and its
base-fee controller counts gas that could have waited as if it could
not. We extend the scale below zero, to $[-\zeta b, \infty)$, by
dividing gas into two camps. Metered gas sets the fee as before; unmetered stand-by gas runs
after it, within a quota of the slack it leaves, and stands aside during
spikes in return for a bounded rebate. We proved that the class displaces
no normal transaction in any block, that it keeps every window within its
target, that its reserve cannot be drained at a profit, and that no party
is worse off block by block.

\parhead{Limits.} The size of the benefit is not established: it depends
on how often the fee is in a spike, how much patient gas runs there, and
how strongly demand responds (Section~\ref{sec:benefit}). The thresholds
$\theta_k$, margins $m_k$ and the gas cap of M2 are to be set from the
record of base-fee episodes. The results compare blocks with the same
history; across blocks, a stand-by transaction can still affect later
transactions through the state it writes, as any transaction can. M3 to
M5 change ArbOS and need a constitutional vote of the DAO.

\parhead{Future work.} The same reserve could pay a discount for
stand-by gas in quiet periods, admitting it below the floor. That needs a
screen against spam, since the floor exists to stop it.

\bibliographystyle{splncs04}
\bibliography{main}

\begin{thebibliography}{10}
\providecommand{\url}[1]{\texttt{#1}}
\providecommand{\urlprefix}{URL }
\providecommand{\doi}[1]{https://doi.org/#1}

\bibitem{elasticity2026}
Anchuri, P., Mamageishvili, A.: Price elasticity of gas demand on {L1} and
  {L2}: Evidence from {Ethereum} and {Arbitrum}. arXiv:2606.13555v3, 11 August
  2026 (2026), \url{https://arxiv.org/abs/2606.13555}

\bibitem{aippga}
{Arbitrum DAO}: [constitutional] {AIP}: Transition {Arbitrum One} ordering
  policy to priority gas auctions ({PGA}). Arbitrum DAO forum (2026),
  \url{https://forum.arbitrum.foundation/t/constitutional-aip-transition-arbitrum-one-ordering-policy-to-priority-gas-auctions-pga/30942}

\bibitem{arbdaoconst}
{Arbitrum Foundation}: The constitution of the {ArbitrumDAO}.
  \url{https://docs.arbitrum.foundation/dao-constitution} (2026), accessed 9
  November 2026

\bibitem{arbdaofees}
{Arbitrum Foundation}: Fee distribution. Arbitrum DAO governance documentation,
  \url{https://docs.arbitrum.foundation/fee-distribution} (2026), accessed 9
  November 2026. States a 0.1 gwei minimum, older than the 0.02 gwei floor read
  on chain

\bibitem{bahrani2024tfm}
Bahrani, M., Garimidi, P., Roughgarden, T.: Transaction fee mechanism design in
  a post-{MEV} world. In: 6th Conference on Advances in Financial Technologies
  (AFT 2024). LIPIcs, vol.~316, pp. 29:1--29:24 (2024).
  \doi{10.4230/LIPIcs.AFT.2024.29}

\bibitem{chao1987priority}
Chao, H.p., Wilson, R.: Priority service: Pricing, investment, and market
  organization. The American Economic Review  \textbf{77}(5),  899--916 (1987)

\bibitem{chung2023foundations}
Chung, H., Shi, E.: Foundations of transaction fee mechanism design. In:
  Proceedings of the 2023 ACM-SIAM Symposium on Discrete Algorithms (SODA)
  (2023)

\bibitem{guo2026tla}
Guo, D.: Letting the base fee be a midpoint: A temporal liquidity authorization
  for {EIP-1559}. Ethereum Research forum, 10 September 2026 (2026),
  \url{https://ethresear.ch/t/letting-the-base-fee-be-a-midpoint-a-temporal-liquidity-authorization-for-eip-1559/25958}

\bibitem{guo2026tlc}
Guo, D.D.: Temporal liquidity crossing for blockchains: An {EIP-1559} extension
  for admission below the base fee. arXiv:2610.30595 (2026),
  \url{https://arxiv.org/abs/2610.30595}

\bibitem{kiayias2023tiered}
Kiayias, A., Koutsoupias, E., Lazos, P., Panagiotakos, G.: Tiered mechanisms
  for blockchain transaction fees. arXiv:2304.06014 (2023),
  \url{https://arxiv.org/abs/2304.06014}

\bibitem{messias2026express}
Messias, J., Ferreira~Torres, C.: The express lane to spam and centralization:
  An empirical analysis of {Arbitrum's} {Timeboost}. arXiv:2509.22143, v3
  (2026), \url{https://arxiv.org/abs/2509.22143}

\bibitem{aippricing}
{Offchain Labs}: {AIP}: Raise the gas target, min {L2} base fee, and improve
  the pricing algorithm. Arbitrum DAO forum, posted 3 November 2025 (2025)

\bibitem{arbfeemgmt}
{Offchain Labs}: Fee management. Arbitrum documentation,
  \url{https://docs.arbitrum.io/launch-arbitrum-chain/chain-config/costs/fee-management}
  (2026), accessed 9 November 2026

\bibitem{arbgasdocs}
{Offchain Labs}: Gas and fees. Arbitrum documentation, read 7 November 2026
  (2026),
  \url{https://docs.arbitrum.io/how-arbitrum-works/deep-dives/gas-and-fees}

\bibitem{nitrosrc}
{Offchain Labs}: Nitro source code: \texttt{arbos/l2pricing},
  \texttt{arbos/l1pricing/l1pricing.go}, \texttt{arbos/tx\_processor.go},
  \texttt{precompiles/ArbGasInfo.go}.
  \url{https://github.com/OffchainLabs/nitro}, master branch, read 14 November
  2026 (2026)

\bibitem{arbblogpeak}
{Offchain Labs}: Predictability at peak demand. Arbitrum blog, 3 March 2026
  (2026)

\bibitem{arbpgadocs}
{Offchain Labs}: Priority gas auction. Arbitrum documentation, read 31 October
  2026 (2026),
  \url{https://docs.arbitrum.io/how-arbitrum-works/priority-gas-auction/pga}

\bibitem{roughgarden2021eip1559}
Roughgarden, T.: Transaction fee mechanism design. In: Proceedings of the 22nd
  ACM Conference on Economics and Computation (EC '21) (2021)

\bibitem{solmaz2025optimistic}
Solmaz, O., Heimbach, L., Vonlanthen, Y., Wattenhofer, R.: Optimistic {MEV} in
  {Ethereum} layer 2s. In: 7th Conference on Advances in Financial Technologies
  (AFT 2025) (2025), arXiv:2506.14768

\bibitem{varian1985price}
Varian, H.R.: Price discrimination and social welfare. American Economic Review
   \textbf{75}(4),  870--875 (1985)

\bibitem{wang2026blockspace}
Wang, W., Saraf, A., Heimbach, L., Babel, K., Zhang, F.: Blockspace under
  pressure: An analysis of spam {MEV} on high-throughput blockchains.
  arXiv:2604.00234, v3 (2026), \url{https://arxiv.org/abs/2604.00234}

\end{thebibliography}
\end{document}